\documentclass[sigconf,screen,nonacm]{acmart}
\setcopyright{none}
\usepackage{algorithmic}
\usepackage{textcomp}
\usepackage{booktabs}
\usepackage[most]{tcolorbox}
\newtcolorbox[auto counter]{takeaway}[1][]{
  colback=black!5, colframe=black!60,
  boxrule=0.4pt, arc=2pt,
  left=3pt, right=3pt, top=2pt, bottom=2pt, boxsep=0pt,
  before skip=3pt plus 1pt, after skip=3pt plus 1pt,
  breakable, enhanced jigsaw,
  before upper={\textbf{Finding~\thetcbcounter:} }, #1}

\graphicspath{{figures/}}


\begin{document}

\title[Where the Interconnect Time Goes in MoE Decode]{Where the Interconnect Time Goes in MoE Decode ---\texorpdfstring{\\}{ }from System-on-Wafer to Scale-Out Clusters}

\author{Renzo Andri}
\affiliation{
  \institution{Huawei}
  \city{}
  \country{}
}

\author{Ahmet Caner Yüzügüler}
\affiliation{
  \institution{Huawei}
  \city{}
  \country{}
}

\author{Donato Francesco Falcone}
\affiliation{
  \institution{Huawei}
  \city{}
  \country{}
}

\author{Lukas Cavigelli}
\affiliation{
  \institution{Huawei}
  \city{}
  \country{}
}
\renewcommand{\shortauthors}{Andri et al.}

\begin{abstract}

Interconnect provisioning is a first-order design problem for prefill/\allowbreak decode-disaggregated Mixture-of-Experts (MoE) serving, yet aggregate communication costs do not identify the limiting resource or the optimization that addresses it. We introduce \emph{boundness}, a per-node attribution of wall-clock time to compute, memory, network transmission, network latency, and synchronization. A trace-driven discrete-event fabric simulator computes this attribution using published microbenchmarks, with wafer router measurements as a reference and checks against production deployments. We replay DeepSeek-V3 decode from a System-on-Wafer (SoW) network-on-chip (NoC) to rack-, pod-, and cluster-scale networks, and four additional MoE models on the SoW. The attribution yields an accounting law with three levers for fabric sizing. Replicating the always-on shared expert removes a structural serialization bottleneck. Dispatch choice affects transmission time; we compare point-to-point all-to-all, all-gather, and router-level multicast. Speculative decoding amortizes the latency term over the mean accepted length. Bandwidth sensitivity depends on batch size: small batches gain little from wider links, while large batches benefit until memory limits performance, spanning 2.0 to 167\,ktoken/s on one 2\,TB/s SoW fabric. MoE layers dominate fabric time, identifying where interconnect improvements can reduce decode time.

\end{abstract}

\maketitle

\section{Introduction}
\label{sec:intro}

LLM serving disaggregates prefill and decode because they stress
different resources~\cite{patel2024splitwise,zhong2024distserve}. A \emph{decode
instance} is a standalone provisioning unit: DeepSeek dedicates 144-GPU
expert-parallel units to decode~\cite{deepseek2025day6}. Generating one token
per request per step gives decode low arithmetic intensity. Distributed
Mixture-of-Experts (MoE) models also move activations to selected experts;
this communication can dominate execution~\cite{deepseek2025isca,tang2026moentwine}.
Interconnect provisioning is therefore a first-order challenge, from on-wafer
networks-on-chip (NoCs) to rack fabrics and multi-rack fat-trees.

Following MoEntwine~\cite{tang2026moentwine}, we describe fabric scale by the
\emph{E/D ratio}, the number of experts per device: a 32-device DGX-class cluster serves DeepSeek-V3's 256 routed experts at $E/D=8$, an NVL72 rack at
$E/D=3.6$, and an SoW array can reach $E/D\le 1$. MoEntwine reports
all-to-all dispatch dominating decode on its 64-die
DeepSeek-V3 SoW, and DeepSeek's infrastructure paper derives decode
ceilings that differ by an order of magnitude between a 400\,Gb/s InfiniBand
cluster and a 900\,GB/s NVLink domain~\cite{deepseek2025isca}. Both
place the fabric on the critical path of MoE decode. A fabric designer needs
to know \emph{which term} of the communication cost limits performance at a given
operating point, and which optimization reduces it.

A compute-versus-communication split cannot distinguish these cases:
labeling decode ``communication-bound'' does not establish that more bandwidth
will help. In our small-batch SoW experiments, latency dominates communication,
but memory can dominate total runtime; wider links offer little gain. At large
batches, bandwidth helps only until memory becomes the binding
constraint. Analytical platform models such as GenZ~\cite{bambhaniya2024genz}
already show regimes where decode throughput is insensitive to bandwidth and falls as link
latency increases. They attribute time per operator and in aggregate, however, with no
synchronization term and no route model, so they expose neither a single-node
serialization floor nor delays from route-level contention.
Message-cost models such as $\alpha$--$\beta$ and LogP~\cite{hockney1994communication,culler1993logp}
likewise do not, by themselves, attribute each node's elapsed time.

\emph{Boundness} decomposes every node's wall-clock time into five
categories: compute, memory, NoC transmission (the bandwidth-limited share
of communication), NoC latency (the distance- and hop-latency-limited
share), and synchronization (idle time waiting for the slowest peer).
Overlapped intervals are attributed to joint categories by
inclusion-exclusion, so that the components account for the full wall clock
exactly. We compute boundness with a
trace-driven discrete-event simulator that replays DeepSeek-V3 decode
traces, with explicit routes, contention, and multicast trees, on SoW
and rack-, pod-, and cluster-scale fabrics from published systems.

The attribution yields \emph{one law with three levers}: mean
node-local, transmission, latency, and synchronization times sum to the step
time; dividing by accepted tokens across the batch gives inverse aggregate
throughput. Shared-expert replication reduces serialization-induced waiting;
multicast removes redundant transmissions and can shorten network waits when
bandwidth limits progress; speculation amortizes latency over accepted tokens.

DeepSeek's EP144 decode already replicates the shared expert on every
GPU~\cite{deepseek2025day6,deepseek2025isca}, so our contribution there is the
attribution of the floor and the benefits and costs of replication.
Deployed systems dispatch with point-to-point all-to-all (DeepEP-style unicast
scatter)~\cite{deepseek2025deepep}, the baseline of our dispatch comparison.

This paper makes the following contributions:
\begin{itemize}
  \item \textbf{Boundness}, a per-node time attribution across fabrics whose
    components account for the wall clock exactly, and a worked example
    showing how the attribution distinguishes latency from bandwidth
    constraints and guides fabric investment
    (Sections~\ref{sec:method:boundness} and \ref{sec:results:batch}).
  \item \textbf{One law, three levers}: a cross-fabric accounting identity
    for per-accepted-token MoE throughput cost, linked to explicit routes
    and contention to explain the effects of replication, dispatch choice,
    and speculation.   \item \textbf{Dispatch schemes, including the deployed baseline}:
    point-to-point all-to-all, all-gather, and router-level
    multicast on identical fabrics and workloads
    (Section~\ref{sec:results:dispatch}); multicast reduces injected MoE bytes by a factor of $1.7$
    but provides similar SoW decode time. At equal bisection cost,
    choosing between a mesh and folded torus affects the frontier less than
    dispatch scheme and expert placement (Section~\ref{sec:results:topo}).
  \item \textbf{An attribution of shared-expert replication}, a deployed
    practice~\cite{deepseek2025day6}: why the shared expert is a structural
    single-node bottleneck, the benefits and costs of replication, and its
    interaction with fabric bandwidth (Section~\ref{sec:results:repl}).
\end{itemize}

\section{Background and Related Work}
\label{sec:related}

\subsection{MoE decode and expert parallelism}
\label{sec:related:moe}

An MoE layer replaces a transformer's dense feed-forward network
with $N$ experts, selecting the top-$k$ per token~\cite{lepikhin2020gshard,fedus2022switch}.
Parameter capacity scales with $N$ while per-token compute remains comparable
to a dense block. Expert parallelism (EP) distributes experts across devices:
tokens are dispatched to selected experts, then their outputs are returned
and combined. DeepSpeed-MoE
measured this dispatch/combine exchange at roughly half of expert-layer
forward time~\cite{rajbhandari2022deepspeedmoe}; Tutel~\cite{hwang2023tutel}
and DeepEP~\cite{deepseek2025deepep} optimize it with hierarchical and
low-latency point-to-point all-to-all kernels;
MegaScale-Infer~\cite{bytedance2025megascaleinfer} disaggregates attention
from experts to reorganize this exchange.
Yu et al.~\cite{yu2026patterns} characterize temporal and spatial
expert-selection patterns across four large MoE models, showing how
prefill-guided placement and hot-expert replication can reduce
decode load imbalance.
DeepSeek-V3~\cite{deepseek2024v3} is our
reference open workload: 671\,B parameters of which
$\approx$37\,B activate per token, 256 fine-grained routed experts plus one
\emph{shared} expert that every token visits, top-8 routing, and multi-head
latent attention (MLA), with published
microbenchmarks~\cite{deepseek2025isca}.

Relevant serving techniques include continuous
batching~\cite{yu2022orca}, paged KV caches~\cite{kwon2023vllm}, and
prefill/decode disaggregation~\cite{patel2024splitwise,zhong2024distserve},
which yields the decode instances we study.

\subsection{Fabrics from SoW to cluster}
\label{sec:related:fabrics}

We use \emph{scale-up} for the SoW NoC, with TB/s links and nanosecond hops.
Cerebras integrates $\sim$900k cores on one wafer with a
2D mesh and router-level multicast~\cite{lie2023cerebras}, and Tesla Dojo
tiles 25 dies into an SoW mesh via InFO\_SoW~\cite{talpes2023dojo}.
We use \emph{scale-out} for rack, pod, or cluster fabrics. NVIDIA's GB200
NVL72 connects 72 GPUs in a switched all-to-all NVLink
domain~\cite{nvidia2024nvl72}, classified here as scale-out despite its scale-up branding. Huawei's CloudMatrix384
connects 384 NPUs over an optical all-to-all pod
fabric~\cite{zuo2025cloudmatrix,trendforce2025cm384}, Google TPU pods use
optically reconfigurable 3D tori~\cite{jouppi2023tpuv4}, and the commodity
tier is a rail-optimized fat-tree~\cite{nvidia2023superpod}. HammingMesh and
rail-only designs argue that ML traffic need not require full
bisection~\cite{hoefler2022hammingmesh,wang2023railonly}. WaferLLM~\cite{he2025waferllm} is the first end-to-end LLM
inference system on real SoW hardware (Cerebras WSE-2); its open
MeshGEMV/MeshGEMM curves are the only published SoW mesh
kernel measurements and a reference point for our SoW hop latency
(Section~\ref{sec:validation}).
For MoE on SoW, Mozart~\cite{luo2025mozart} co-designs MoE
\emph{training} on 3.5D chiplets around a fixed network-on-package tree;
Ouroboros~\cite{liu2026ouroboros} pipelines LLM inference through a
full-wafer SRAM compute-in-memory array. Neither decomposes decode time
to guide fabric provisioning.
BusyBarn~\cite{cui2026busybarn} jointly optimizes inter-die and
intra-die LLM mapping on HBM-backed wafer-scale chiplet systems;
its BALD algorithm balances link load and path length for
point-to-point and multicast communication while tolerating
node and link failures.

\subsection{Positioning against MoEntwine}
\label{sec:related:moentwine}

MoEntwine~\cite{tang2026moentwine} is the closest prior work: it targets
expert-parallel MoE inference on SoW systems, introduces the E/D-ratio
framing we adopt, and reports that entwined-ring co-mapping of
attention and MoE plus non-invasive expert migration reduce
communication by up to 62\% on a fixed SoW mesh. MoEntwine optimizes the
\emph{mapping and scheduling within a fixed mesh}, reporting per-cluster
breakdowns (MoE computation, all-to-all, migration). We
\emph{attribute time per node} to five categories to explore meshes, tori,
buses, switched domains, and fat-trees under different dispatch schemes,
expert placements, batches, and speculation lengths. Using their stated 64-die
DeepSeek-V3 SoW, our simulator attributes 12--24\% of wall-clock time to communication
at 1--4\,TB/s and the rest to HBM reads. The two models therefore place this
configuration in different regimes. Their paper does not report an absolute time
breakdown, link latency, or baseline mapping sufficient to explain the difference.
Reproducing the reported 62\% reduction would also require implementing their
mapper and balancer.
We discuss the differences in all-gather dispatch and expert replication
in Sections~\ref{sec:method:sim} and~\ref{sec:results:repl}.
MoEntwine uses ASTRA-sim's analytical network backend; we calibrate against
published microbenchmarks and compare contended transfers with a published performance floor
(Section~\ref{sec:validation}).

\subsection{Evaluation frameworks and validation practice}
\label{sec:related:sim}

LLMCompass~\cite{zhang2024llmcompass} validates hardware models against
three platforms at 4--11\% error; Vidur~\cite{agrawal2024vidur},
Splitwise~\cite{patel2024splitwise}, and DistServe~\cite{zhong2024distserve}
validate against serving clusters they operate.
Closest in scope is LLMServingSim2.0~\cite{cho2025llmservingsim2}:
it models heterogeneous hardware and serving techniques using profiled
operator latencies; we instead simulate the fabric itself, with the explicit
routes, link contention, and multicast trees the SoW regime
requires. Network simulators such as
ASTRA-sim~\cite{won2023astrasim} establish fidelity at the component level.
The lack of measured MoE-on-wafer results motivates our staged calibration
and validation in
Section~\ref{sec:validation}. Boundness itself adapts top-down cycle
accounting~\cite{yasin2014topdown} from the core pipeline to the
node and fabric levels of a distributed decode instance: each wall-clock
interval is attributed to its limiting resource, with overlap accounted for explicitly.

\section{Methodology}
\label{sec:method}

\subsection{Scope: sizing fabrics for decode instances}
\label{sec:method:scope}

We size interconnects for dedicated \emph{decode instances} that receive KV
caches from separate prefill instances~\cite{patel2024splitwise,zhong2024distserve,deepseek2025day6}.
We replay autoregressive decode, representing prefill's context by the KV cache.
Prefill provisioning requires separate analysis because of its greater
arithmetic intensity and different collective mix.

\subsection{Evaluation platform}
\label{sec:method:platform}

\begin{figure}[t]
  \centering
  \includegraphics[width=\columnwidth]{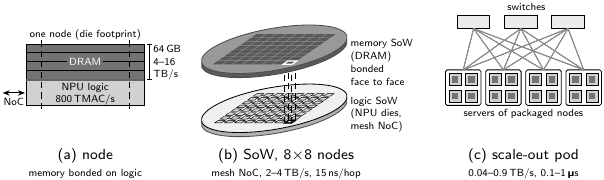}  \caption{Modeled systems: (a) a node with memory bonded to the NPU die;
    (b) a memory SoW bonded on a logic SoW of 64 nodes; (c) packaged nodes joined by switches.}
  \label{fig:arch}
\end{figure}

Our SoW results are \emph{simulation projections from a
fabric model checked against deployed fabrics}; no
measured system matches the modeled architecture (Section~\ref{sec:validation}). The
system bonds a \emph{memory SoW face to face with a logic SoW}
(Figure~\ref{fig:arch}(a,b)): the logic SoW tiles 64 reticle-sized NPU dies
(21.4$\times$21.4\,mm$^2$, a square approximation of the 456\,mm$^2$ die in~\cite{liao2021ascend}) in an $8\times8$ mesh in the style of Tesla Dojo's
InFO\_SoW~\cite{talpes2023dojo}. Each die and its DRAM tile (termed HBM here)
form a node with 800\,TMAC/s of INT8 compute, 4--16\,TB/s of HBM
bandwidth, and 64\,GB of HBM capacity. Vertical bonding adds
memory capacity and bandwidth while leaving the logic SoW
dedicated to compute and communication.

Memory capacity motivates this architecture. Cerebras' WSE-2
wafer~\cite{he2025waferllm,lie2024cerebras} holds 40\,GB of SRAM, whereas
DeepSeek-V3 requires $>$600\,GB for parameters alone. WaferLLM and
Ouroboros~\cite{liu2026ouroboros} use on-wafer SRAM for inference. In our
stacked-HBM design, expert weights and the KV cache reside in each node's local HBM.
Decode's low arithmetic intensity makes HBM reads a major cost, while the
on-wafer NoC carries activation traffic.

\subsection{Workload traces and models}
\label{sec:method:traces}

Our trace generator\footnote{The generator, simulator, trace pipeline, and
figure-reproduction configurations will be open-sourced.} maps an LLM and its parallelization onto an $n\times n$ logical
node grid. Per node, it emits ordered kernels annotated with (i)~arithmetic operations
$W_{\text{ops}}$, (ii)~bytes read from off-chip memory $V_{\text{hbm}}$, and
(iii)~for communication kernels, the payload size and peer set. The
parallelization spans data, tensor, pipeline, sequence, and expert
parallelism, together with shared-expert replication and the MoE communication
pattern (point-to-point all-to-all, all-gather, or multicast). Parallelism is configured independently for the
attention and FFN sub-layers. Kernels
fall into six categories: dense compute, multicast, all-gather, unicast
(point-to-point), all-reduce, and barriers.

The primary workload is DeepSeek-V3 decode
(Section~\ref{sec:related:moe}), with 256 routed experts distributed across
64 nodes ($\mathit{ep}=64$, hence $E/D=4$) and attention parallelized
across the same nodes. Expert routing follows a heavily skewed empirical
distribution measured from DeepSeek-V3 activations.
We evaluate four additional models over a smaller set of configurations in
Section~\ref{sec:results:generality}.
DeepSeek-V4-Pro~\cite{deepseek2026v4pro} retains the shared-expert MoE but
replaces MLA with a sparse-attention hybrid, alternating compressed and
heavily compressed attention layer by layer over a single shared key/value
head. It has 384 routed experts and 49\,B active parameters. Its skewed
per-layer routing marginals allow us to evaluate it under non-uniform routing.
Kimi K2~\cite{team2025kimi}
shares DeepSeek-V3's architecture class with 384 routed experts, and
Qwen3-235B~\cite{yang2025qwen3} and
Mixtral-8$\times$22B~\cite{jiang2024mixtral} are
grouped-query-attention
MoEs \emph{without} a shared expert, providing a contrast for the
shared-expert analysis. We use uniform routing for these
three models; these sweeps do not incorporate the Kimi K2 and Qwen3
routing traces released by Yu et al.~\cite{yu2026patterns}. Mixtral's eight
experts preclude 64-way expert parallelism, so it is tensor-parallel.

\subsection{Fabric simulator}
\label{sec:method:sim}

A discrete-event simulator\textsuperscript{1} advances a nanosecond-resolution
clock to the next finish time, releases completed kernels' resources, and
schedules each idle node's next kernel. Dense kernels follow a roofline model, \begin{equation}
  t_{\text{kernel}}
    = \max\!\Big(
        \tfrac{W_{\text{ops}}}{P},\;
        \tfrac{V_{\text{hbm}}}{\mathit{BW}_{\text{hbm}}}
      \Big) ,
  \label{eq:roofline}\end{equation}
where $P$ is per-node peak compute throughput and $\mathit{BW}_{\text{hbm}}$ is HBM bandwidth.

The fabric is a directed graph whose edges carry a per-hop latency
$\ell_e$ and a bandwidth capacity $C_e$, divided equally among the routes using
that edge. At fixed allocated bandwidths $\mathit{BW}_e$, a message of $S$ bytes on path $\mathcal{P}$ takes
\begin{equation}
  t_{\text{comm}}
    = \sum_{e\in\mathcal{P}} \ell_e
    \;+\; \frac{S}{\min_{e\in\mathcal{P}} \mathit{BW}_e},
  \label{eq:comm}
\end{equation}
a latency term plus a bandwidth term set by the bottleneck link. Because the
bottleneck changes as neighboring routes start and stop, the simulator
tracks remaining bytes per route and recomputes delivery times on every
bandwidth change. Route selection uses Equation~(\ref{eq:comm}) as its cost in a
bandwidth-aware extension of Dijkstra's
algorithm~\cite{dijkstra1959note} whose labels absorb the bandwidth-term
increase whenever the relaxed edge becomes the path's new bottleneck. Route
selection thus accounts for both latency and current link load.
Routes are fixed per message, and messages are unchunked flows, so
there is no queueing or pipelining. A node runs one kernel at a time:
communication overlaps compute only within a kernel and across chained
multicasts, not across kernels or microbatches.

\begin{figure}[t]
  \centering
  \includegraphics[width=0.92\columnwidth]{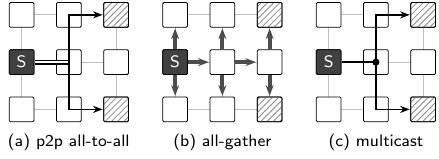}  \caption{\protect~Dispatch carriers on a mesh: S sends one token to its two expert
    nodes (hatched). (a)~One unicast per destination; (b)~the whole local batch
    (thick) to every expert node; (c)~once along a tree, replicated at the branch.}
  \label{fig:dispatch_schemes}
\end{figure}

\textbf{Dispatch schemes.} MoE dispatch must deliver each token's activations
to every node hosting one of its selected experts. We model three carriers
(Figure~\ref{fig:dispatch_schemes}).
\emph{Point-to-point all-to-all} groups each source's tokens by destination
and sends one unicast flow to each destination. This deployed scheme
(DeepEP-style unicast scatter~\cite{deepseek2025deepep}) is our baseline.
\emph{All-gather} sends each source's whole activation batch to all expert-hosting
nodes, including unselected destinations. Its spanning-tree implementation
carries each source's payload once per shared branch, retaining redundant
payload costs while sharing links.
This all-gather carries \emph{MoE dispatch}, distinct from the
all-gather MoEntwine retains inside the attention
all-reduce~\cite{tang2026moentwine}. \emph{Multicast}
uses the same tree carrier but restricts each source's payload to the
destinations that host the selected experts, removing all-gather's payload
redundancy while preserving link sharing. Routes from the source to the
destination set form a tree, compressed into
non-overlapping edge segments so bandwidth is charged once per shared branch
and each activation crosses every link at most once, replicated at branch
points. This is tree-based hardware multicast in the lineage of virtual circuit
tree multicasting~\cite{jerger2008vctm}; Cerebras' SoW fabric provides
such router-level multicast natively~\cite{lie2023cerebras}. The \emph{chained} multicast
variant starts each independent multicast as soon as the source has sent the
last byte of the previous one; the unchained variant blocks the source until
all receivers finish.
Multicast applies to the dispatch leg only: expert outputs are unique per
token, so the combine offers no sharing for a tree to exploit and uses the
same per-destination exchange under every carrier.
All-reduce is a ring reduce-scatter plus all-gather with one finish time.

\textbf{Topologies.} We replay the same trace on a 2D mesh, plain and folded 2D
torus, 3D torus, row/column full mesh, a shared bus (one medium per row and per
column, e.g.\ an optical fiber, shared by concurrent transfers
and connecting each pair of attached nodes in one hop), a hierarchical
CloudMatrix-like fabric, a non-blocking switched all-to-all (NVL72-like), a
fat-tree, a TPU-pod-like 3D torus, and HammingMesh, with per-link
bandwidths and per-hop latencies parameterized from published
specifications (Table~\ref{tab:fabricparams}). Three of these are two-tier: the
CloudMatrix-like fabric and HammingMesh pair a local high-bandwidth tier with a
switched global one, and the fat-tree combines InfiniBand host ports with the
intra-node NVLink domain shared by the eight GPUs of a DGX node. We also replay the
fat-tree's InfiniBand tier alone. This configuration is more transmission-bound
and helps isolate the effects of the levers in Section~\ref{sec:law}.
On wafer we size the mesh and the folded torus at equal bisection cost. A
torus cut crosses twice the links of a mesh cut, and folding carries each
link across an intermediate die at twice the physical span, so the torus
gets half the mesh's per-link bandwidth (2 versus 4\,TB/s,
Table~\ref{tab:fabricparams}). Per-hop latency is held equal, which favors
the torus; Section~\ref{sec:results:topo} finds no torus advantage even
under that bias.

\begin{table}[t]
  \centering
  \caption{Per-fabric link bandwidth and per-hop latency: our
    parameterizations (top) and published systems (bottom).}
  \label{tab:fabricparams}
  \scriptsize
  \setlength{\tabcolsep}{3.5pt}
  \begin{tabular}{llll}
    \toprule
    Fabric & Regime & Link bw & Hop lat. \\
    \midrule
    Folded torus     & SoW scale-up  & 2048\,GB/s & 15\,ns \\
    Mesh             & SoW scale-up  & 4096\,GB/s & 15\,ns \\
    Torus / mesh     & scale-out       & 150\,GB/s  & 280\,ns \\
    3D torus         & scale-out       & 100\,GB/s  & 280\,ns \\
    Shared bus$^{\star}$       & scale-out       & 300\,GB/s$^{\S}$ & 0.28/1.0\,\textmu s$^{\S}$ \\
    FullMesh$^{\star}$         & scale-out       & 43\,GB/s & 280\,ns \\
    \midrule
    All-to-all (NVL72-like)$^{\star}$~\cite{nvidia2024nvl72} & rack & 900\,GB/s$^{\dagger}$ & 0.5\,\textmu s \\
    CloudMatrix-384$^{\P}$~\cite{zuo2025cloudmatrix} & pod & 392\,GB/s$^{\dagger}$ & 0.5\,\textmu s \\
    Fat-tree (SuperPOD)$^{\star}$~\cite{nvidia2023superpod} & cluster & 450/50\,GB/s$^{\ddagger}$ & 0.1/0.33\,\textmu s \\
    \quad scale-out tier only$^{\star}$ & cluster & 50\,GB/s & 330\,ns \\
    TPU-v4 pod$^{\star}$~\cite{jouppi2023tpuv4} & pod & 50\,GB/s & $\sim$1\,\textmu s \\
    HammingMesh$^{\star}$~\cite{hoefler2022hammingmesh} & cluster & 100/50\,GB/s & 0.1/0.33\,\textmu s \\
    \bottomrule
    \multicolumn{4}{@{}p{0.98\columnwidth}@{}}{\vspace{1pt}
      Rack/pod/cluster are scale-out spans. $\star$replayed in Section~\ref{sec:results}; other rows are parameter
      comparisons only. $\dagger$aggregate per-node bandwidth through a
      non-blocking switch, not per-link. $\S$per-bus, shared by all concurrent
      transfers; each node joins one row and one column bus; hop latency
      0.28\,\textmu s in Figs.~\ref{fig:law}(a) and~\ref{fig:crossfabric},
      1.0\,\textmu s in Fig.~\ref{fig:boundness_scaleupout}.
      ~$\ddagger$intra-node NVLink / inter-node InfiniBand;
      Fig.~\ref{fig:law}(a) replays both tiers and Fig.~\ref{fig:crossfabric}
      the InfiniBand tier alone; every tier is
      non-blocking (1:1), as in the SuperPOD.
      ~$\P$package-level (two-die) figure; the 320-die replay
      of Section~\ref{sec:validation:tier3} uses the per-die
      196\,GB/s.} \\
  \end{tabular}
\end{table}

\subsection{Boundness: the attribution metric}
\label{sec:method:boundness}

Boundness attributes every interval of a node's wall-clock time to the
resource that limits it: compute (arithmetic throughput), memory (HBM
accesses), NoC transmission (bandwidth-limited communication), NoC latency
(per-hop delay), or synchronization (waiting on the slowest peer). These
categories guide interpretation of the fabric-sizing law
(Section~\ref{sec:law}). NoC transmission is charged at line rate; a kernel
whose issue rate is below the link rate, such as dispatch performed by the node's
own cores, incurs node-side work; we attribute that excess time to compute.

When a kernel overlaps resources, the overlapped time is assigned to the
joint category (e.g., $\min(c,m)$ for compute time $c$ and memory time $m$) and removed from
the individual totals by inclusion--exclusion. A chained sender is charged
only until its last byte is sent; subsequent drain waits are split between
propagation latency and synchronization. Including final idle intervals,
the components partition each node's full simulation timeline; we check
their sum against the wall clock on every run.
We report time per output token per request (TPOT, ms) and aggregate
throughput (ktoken/s). Speculation credits $\tau$ accepted tokens per request
per step, or $B\tau$ across batch $B$.

\subsection{Speculation model}
\label{sec:method:spec}

Speculative decoding drafts several candidate tokens and verifies them in
one target forward pass, keeping the accepted
prefix~\cite{leviathan2023speculative,chen2023accelerating}. We study its effect
on fabric sizing using existing mechanisms. Per request, the model uses speculation length
$s$ (drafted tokens per step) and mean accepted tokens per step $\tau$, taken from
FastMTP's published acceptance curve for a tuned multi-token-prediction (MTP)
draft~\cite{cai2025fastmtp}, measured on the dense MiMo-7B
($\tau_0=1.0$, $\tau_1=1.8$, $\tau_2=2.35$, $\tau_3=2.71$, $\tau_4=2.89$, plateauing
at 3.15 by $s=7$). Our $\tau_8=3.2$ extrapolates that plateau. The curve's first
point agrees with DeepSeek's production report of 80--90\% MTP acceptance and
$1.8\times$ throughput~\cite{deepseek2025isca}, which provides an
anchor for MoE models (Table~\ref{tab:tier1}).
Speculation enters the traces as the verification width: each decode step
processes $1+s$ query tokens per request in a single target forward pass,
so each MoE layer performs one dispatch/combine exchange per step, whose volume
grows with $s$. Draft execution is not modeled, so the reported gains are
upper bounds at the assumed acceptance rates. An MTP draft adds up to $s$
module calls per step. If each costs no more than the mean layer time of
DeepSeek-V3's 61-layer target pass, omitted draft time is at most $s/61$ of
target time: 6.6\% at $s=4$ and 13.1\% at $s=8$. This is a conditional estimate.
CPU n-gram drafting (SSSD~\cite{marzollo2026sssd}) adds no accelerator work or
dispatch traffic, but has its own host overhead and acceptance rate.

\section{One Law, Three Levers}
\label{sec:law}

Boundness gives an accounting law for throughput cost. For an MoE layer on
fabric $f$, let $\bar t_g=N^{-1}\sum_{i=1}^{N}t_{i,g}$ denote the mean time
charged to group $g$ for that layer across $N$ nodes. Its attributed cost per
accepted token is
\begin{equation}
  t_{\text{tok}}^{f} = \frac{
    \bar t_{\text{local}} + \bar t_{\text{tx}}
    + \bar t_{\text{lat}} + \bar t_{\text{sync}}
  }{B\tau_s},
  \label{eq:law}
\end{equation}
where the groups are local work, transmission, latency, and synchronization.
Local work includes compute, memory, joint overlap categories, and modeled
overhead; each interval is counted once. Charges follow kernel layer tags
over the common decode-step timeline, including final idle waits. Thus the
numerator is a layer's attributed contribution, not its standalone elapsed
time. Summing the normalized costs of all layers and other contributions gives
inverse aggregate throughput exactly. Here $B$ is the request batch and $\tau_s$ the mean accepted
tokens per request at speculation length $s$; $B\,t_{\text{tok}}^f$ is the
layer's contribution to per-request TPOT.

Communication follows the per-route model of Equation~(\ref{eq:comm}), with
bandwidth shares updated as routes start and finish. Dispatch and combine
are simulated separately; multicast carries each payload once per shared
tree branch. The event timeline accounts for concurrent transfers and
overlap, separating transmission and propagation from subsequent drain waits.
It therefore determines $\bar t_{\text{tx}}$, $\bar t_{\text{lat}}$, and
network-induced synchronization jointly. Synchronization also includes
waiting caused by expert-load imbalance.

We distinguish \emph{injected bytes}, the source payloads specified by the
traces before routing, from \emph{link bytes}, payload summed over traversed
modeled links. Multicast replication changes their relationship. Neither
byte count alone determines mean attributed transmission time: additional
network work can also increase synchronization while nodes wait for it.

Equation~(\ref{eq:law}) identifies three controls:
\begin{itemize}
  \item \textbf{Replication} reduces the shared-expert contribution to
    $\bar t_{\text{sync}}$. Without it, every token of every step
    visits one shared-expert node regardless of fabric bandwidth. The
    ablation isolates this bottleneck from other sources of waiting
    (Section~\ref{sec:results:repl}).
  \item \textbf{Multicast dispatch} removes redundant transmissions on shared
    branches. This can reduce TPOT when bandwidth limits progress, including
    time spent waiting for transfers to finish
    (Section~\ref{sec:results:dispatch}).
  \item \textbf{Speculation} amortizes attributed time over $\tau_s$ at fixed $B$.
    Latency and weight reads can be shared across verified tokens, while
    dispatch volume and other node work grow with speculation length.
    The net gain depends on these costs and acceptance
    (Section~\ref{sec:results:spec}).
\end{itemize}
Batching amortizes step time over $B$ requests, while changing traffic volume and the dominant term:
small batches can be memory-bound even when latency dominates communication,
whereas large batches use bandwidth until the memory component of
$\bar t_{\text{local}}$ limits performance.

\section{Validation on Three Deployed Fabrics}
\label{sec:validation}

We check published decode deployments on three fabrics:
CloudMatrix384's flat switched bus, H100's two-tier NVLink/InfiniBand cluster,
and GB200 NVL72's rack-scale NVLink domain. Datasheets and operator benchmarks
set baseline parameters. Subsequent profile-based refinements are
calibration; separate end-to-end measurements provide the deployment checks.
The SoW mesh and
torus assume 15\,ns per hop between reticle-sized nodes, covering a
multi-cycle router pipeline and a cross-reticle link. WaferLLM's WSE-2
router forwards a 32-bit message one core in one 1.1\,GHz
cycle~\cite{he2025waferllm}, so its per-hop figure does not transfer
directly. Repeating the capacity-feasible folded-torus mapping search at
15, 100, and 300\,ns raises batch-1 TPOT from 0.492 to 0.637 and 0.979\,ms;
batch-16 TPOT rises from 1.795 to 2.023 and 2.519\,ms.
Batch-2048 TPOT increases by approximately 2\% and 5\%.
Small-batch absolute latency is therefore sensitive to the assumed hop latency.

\subsection{Component anchors}
\label{sec:validation:tier1}

DeepSeek's EP144 measurements~\cite{deepseek2025isca} provide the component
anchors in Table~\ref{tab:tier1}. Rows above the rule calibrate parameters.
The bottom row checks equal-division link sharing and route accounting:
effective per-GPU all-to-all bandwidth exceeds 40\,GB/s during EP dispatch
on a 50\,GB/s fabric.
Replaying the DeepSeek-V3 decode trace with
per-destination-unicast dispatch on a non-blocking 50\,GB/s fabric and
measuring each node's scattered bytes over its dispatch window (about
1.9\,MB per node per MoE layer, the scale of the published microbenchmark)
yields a mean of 27\,GB/s. The replay uses different traffic from
the benchmark: it routes tokens using measured MMLU statistics without expert load
balancing and sends every token to one of eight shared-expert copies, so the
hottest node receives twice the mean ingress. With the benchmark's traffic---
balanced routing and the shared expert on every GPU---the same simulator
sustains 42\,GB/s, about 6\% above the reported 40\,GB/s lower bound.
That bound does not establish the exact prediction error. Balancing the routing
alone gives 30\,GB/s and a local shared expert alone 31\,GB/s. In every phase
of a traced MoE layer, the simulated time is within 13\% of the line-rate time
of the most loaded node, so the transmission term captures the workload's
ingress concentration.
For an isolated MoE layer, simulated dispatch and combine times differ by
4--21\% from DeepEP's published low-latency kernels
(H800, 400\,Gb/s, 128 tokens per GPU) at EP 32--256, without tuning.
The simulator underpredicts time from EP 64 upward; the residual corresponds
to 14--67\,\textmu s of per-kernel overhead omitted by the flow model.

\begin{table}[t]
  \centering
  \small
  \caption{Component anchors: calibration parameters and simulation results based on
    production EP144 measurements~\cite{deepseek2025isca}. The 6\% comparison is
    relative to the reported bandwidth lower bound.}
  \label{tab:tier1}
  \begin{tabular}{@{}p{3.9cm}llr@{}}
    \toprule
    anchor & published & simulated & role \\
    \midrule
    32-token EP dispatch, 400\,Gb/s IB & 120.96\,\textmu s & pinned & = \\
    64\,B latency, IB same-leaf & 2.8\,\textmu s & pinned & = \\
    64\,B latency, NVLink & 3.33\,\textmu s & pinned & = \\
    MTP acceptance $\tau$ & $\approx$1.8 & pinned & = \\
    \midrule
    effective per-GPU a2a bw & $>$40\,GB/s & 42\,GB/s & $+6\%$ \\
    \bottomrule
  \end{tabular}\end{table}

\subsection{CloudMatrix384: a flat switched bus}
\label{sec:validation:tier3}

CloudMatrix384 decodes with one speculative token at 70\%
acceptance~\cite{zuo2025cloudmatrix}. It reports 49.4\,ms TPOT with 96 requests per
dual-die NPU, and 487 and 269 tokens/s per die at batches of 24 and 8 per NPU,
respectively. We model its 320 decode dies using the same paper's per-die
specifications: 527 TOPS at INT8 and 1.6\,TB/s HBM bandwidth. Placement follows the
deployment: 256 dies each host one routed expert, 32 hold redundant copies of
each layer's hottest experts (EPLB), and 32 host the shared expert. Tensors are INT8, and the replay credits
each iteration with the deployment's 1.7 accepted tokens per request.
The paper's operator table calibrates communication: a
10\,\textmu s per-operation latency at an effective 56\,GB/s reproduces its
dispatch and combine latencies at EP 64--256 with 7.8\% rms error. The
effective rate is roughly a quarter of the 196\,GB/s Unified Bus link rate, consistent
with the direct-write dispatch from the vector cores that the paper
describes. We model attention at the deployment's
4K context and BF16 rate, and use the paper's per-operator measurements for
two vector stages omitted from the base traces: the MLA prologue and gating.
With these settings, predictions differ from the three published end-to-end
points by $+8$\%, $-5$\%, and $+13$\%, and fall within 25\% of six
of the seven per-layer operator times reported at batch 96.
The exception is combine, whose time the model overpredicts. Under the measured
routing, the ingress links of the hottest experts saturate under any
link-sharing rule. With balanced routing and work-conserving max-min sharing,
the whole MoE layer is within 2\% of the published time.
Removing the 32 redundant experts exposes the effect of load imbalance.
Each layer's hottest expert receives a median $4.5\times$ the mean load
and determines the MoE barrier time; synchronization then accounts for 59\%
of the step.

\subsection{H100 cluster: two-tier NVLink and InfiniBand}
\label{sec:validation:h100}

SGLang reports DeepSeek-V3 decode on 72 H100 GPUs in nine
eight-GPU nodes connected by InfiniBand, at 2,785 output tokens/s per GPU with
256 requests per GPU, EP72, 32 redundant experts, and DeepEP's
low-latency dispatch~\cite{lmsys2025ep,deepseek2025deepep}. We model a
rail-optimized, non-blocking SuperPOD with 450\,GB/s NVLink inside a node and
one 50\,GB/s InfiniBand port per GPU. We scale the datasheet's FP8 rate and HBM
bandwidth by the kernel efficiencies published by DeepSeek for
the deployment's tensor shapes: 49\% for expert GEMM~\cite{deepseek2025deepgemm}
and 90\% for MLA decode~\cite{deepseek2025flashmla}. The model predicts 2,835
tokens/s per GPU ($+1.8$\%) and 1.51\,ms per MoE layer, compared with 1.49\,ms
in SGLang's profile. This replay uses uniform routing to approximate the
balance achieved by EPLB; with the measured, unbalanced routing it
predicts 1,698 tokens/s per GPU. The 50\,GB/s port limits dispatch, and DeepEP
achieves 43--46\,GB/s~\cite{deepseek2025deepep}, supporting a link-level model
at this operating point.

\subsection{GB200 NVL72: a rack-scale NVLink domain}
\label{sec:validation:nvl72}

SGLang also serves the same model on 48 GPUs of a GB200 NVL72 at
7,583 tokens/s per GPU and publishes a batch sweep from 64 to 768 requests
per GPU~\cite{lmsys2025gb200a}; a later configuration includes a per-kernel
profile of one decode iteration~\cite{lmsys2025gb200b}. With the H100
efficiencies and NVLink at its 900\,GB/s line rate, the model predicts
14,464 tokens/s per GPU against the published 7,583, over-predicting by
91\% at the batch of 768 implied by the published launch flags. The profile identifies the gap. The
GPU is idle for 0.6\% of the iteration, and the fully exposed dispatch moves
about 45\,MB per GPU in 302\,\textmu s, roughly 150\,GB/s or a sixth of the
link rate. Vector operations omitted from our base traces, such as normalization and
RoPE, take 216\,\textmu s per layer. Using this profile to set the dispatch kernel's issue rate,
vector-operation times, and MLA kernel time brings the throughput predictions
within 24\% and 25\% of the published values at batches 512 and 768. At batch
256 and below it still over-predicts by 55--168\%, because one profile cannot separate
the fixed per-layer latency of DeepEP's dispatch from its rate.
On NVL72 and CloudMatrix384, the cores issuing dispatch writes limit
throughput to roughly a sixth and a quarter of the link rate. The additional
time belongs to compute (Section~\ref{sec:method:boundness}) and is omitted
from Section~\ref{sec:results}, whose absolute throughput is therefore an upper bound.

\subsection{Robustness to kernel efficiency}
\label{sec:validation:robust}

We sweep kernel efficiency from 30\% to 100\% of the node-local compute and
memory roofline (Equation~\ref{eq:roofline}), keeping fabric parameters fixed.
Folded-torus-class fabrics slow by roughly $2.4\times$ from 100\% to 30\%
efficiency, but the observed fabric ranking and boundness ordering persist.
This empirical robustness does not guarantee invariant replication or
speculation speedups when node-local work changes relative to fabric cost.
We keep the default efficiency of 1.0; the deployment checks
set it from published kernel measurements (Section~\ref{sec:validation:h100}). Varying compute and memory
efficiencies separately (50--90\%) also preserves fabric ordering and narrows
the batch-2048 spread from fat-tree to SoW from $4.5\times$ to $3.2$--$3.7\times$.
Scaling all link bandwidths uniformly by $0.68$--$1.46\times$ largely preserves fabric ordering,
reversing only a pair separated by 1.1\%. Applying opposite extremes to
different fabrics reverses only pairs within $1.6\times$.
No lever's gain changes sign, and the SoW
multicast speedup remains $0.99$--$1.00\times$. Per-fabric EP-kernel rates can reorder fabrics
(Section~\ref{sec:results:crossfabric}).
Bounding the effect of omitted cross-kernel overlap, using full per-layer
overlap and a two-microbatch pipeline, reverses no pair in
Figure~\ref{fig:crossfabric} separated by more than $1.05\times$ at batches 512--2048.

\section{Results}
\label{sec:results}

Unless stated otherwise, experiments use the 64-node $8\times8$ SoW of
Section~\ref{sec:method:platform} with the folded-torus scale-up parameters
of Table~\ref{tab:fabricparams}, DeepSeek-V3 decode with $\mathit{ep}=64$
($E/D=4$), the empirical expert distribution, and multicast dispatch with the
shared expert on every eighth node. Scale-out experiments use the
corresponding fabric parameters from the table.

\begin{figure*}[t]
  \centering
  \includegraphics[width=0.99\textwidth]{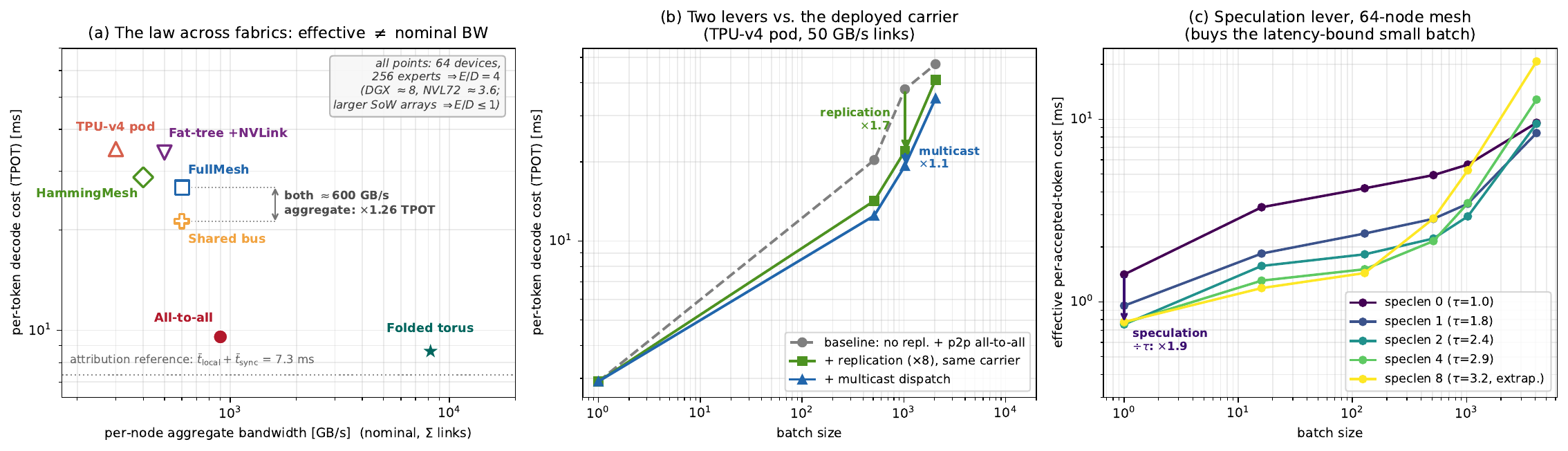}
  \caption{One law (a), three levers (b,c).
    \textbf{(a)} TPOT at batch 2048 versus nominal per-node aggregate
    bandwidth (degree $\times$ per-link) for the fabrics of Table~\ref{tab:fabricparams}
    (HBM 8\,TB/s, prefill 2048); dotted: the torus local-plus-sync
    attribution reference; bracket: the iso-aggregate, iso-latency FullMesh/shared-bus pair;
    hollow markers: configurations exceeding 64\,GB HBM. \textbf{(b)} Both large-batch levers
    on the TPU-v4 pod, arrows at batch 1024, against p2p all-to-all.
    \textbf{(c)} \protect~Speculation length on the 64-node mesh.}
  \label{fig:law}
\end{figure*}

Figure~\ref{fig:law} applies the attribution of Section~\ref{sec:law}.
Panel~(a) compares fabric classes at batch 2048, the largest batch evaluated
on every fabric. TPOT depends on
bandwidth: moving from the 300\,GB/s TPU-pod to the 900\,GB/s all-to-all
domain lowers TPOT from 35\,ms to about 10\,ms. The x-axis is \emph{nominal}
aggregate bandwidth. The dotted line sums $\bar t_{\text{local}}+\bar t_{\text{sync}}$
over all layers of the finite-bandwidth folded-torus run: 7.3\,ms of its
8.7\,ms TPOT at 2\,TB/s per link. This attribution reference includes
network-dependent waits. Across fabrics, routed flows share different links,
affecting both transmission and these waits.
At matched per-node aggregate bandwidth of
$\approx\!600$\,GB/s, the shared bus (two 300\,GB/s
buses) is $1.26\times$ faster than the full mesh (fourteen 43\,GB/s links),
showing that aggregate bandwidth alone does not determine TPOT.
The fat-tree point includes both DGX tiers: a
50\,GB/s InfiniBand host port and the 450\,GB/s NVLink domain shared by the eight GPUs of
a node, with every switch tier non-blocking as in the SuperPOD.
Replaying the identical trace on the InfiniBand tier alone takes
$1.14\times$ as long (39 against
34\,ms).
Larger SoW arrays extend the E/D axis below the $E/D=4$ of our 64-node system:
at 256 dies ($E/D=1$, batch 1024), four fabrics retain their ranking and each
gains $1.5$--$1.9\times$.

Panels~(b) and~(c) isolate the three levers in their respective regimes.
Panel~(b) measures the two large-batch levers on the TPU-v4 pod, whose
50\,GB/s links keep the transmission term large, relative to
per-destination all-to-all, the deployed baseline (37.8\,ms at batch
1024). Replication removes the shared-expert bottleneck and gains $1.7\times$
($37.8\rightarrow22.0$\,ms); multicast removes redundant transmissions for a
further $1.14\times$ ($\rightarrow19.3$\,ms). At batch 2048 the unreplicated pod
is already transmission-bound ($47\%$ against $33\%$ synchronization), so
replication gains only $1.15\times$ while multicast grows to $1.18\times$.
On the non-blocking fat-tree's InfiniBand tier replication gains $2.3\times$ but
multicast only $1.01\times$: without oversubscribed uplinks, multicast offers
little relief over point-to-point dispatch.
On the single-hop NVL72-like domain, multicast reduces performance ($0.91\times$), since
point-to-point dispatch is already near-optimal there
(Section~\ref{sec:results:dispatch}). Both replication and multicast have no
effect at batch~1 on the TPU-v4 pod
(2.9\,ms for all three configurations), where neither term binds. Speculation benefits
small batches (panel~c, 64-node mesh): amortizing step time
over accepted tokens gains $1.5\times$ at batch~1 at the production-measured
$\tau=1.8$ ($1.41\rightarrow0.95$\,ms) and up to $1.9\times$ at
$s=2$ ($\rightarrow0.75$\,ms). Longer drafts gain nothing more at batch~1,
because FastMTP's acceptance saturates while each draft adds the
node work and dispatch volume for $B$ more tokens:
at batch 4096, one draft gains $1.14\times$, two break even, and four or more reduce performance.

\subsection{The serialization floor: shared-expert replication}
\label{sec:results:repl}

\begin{takeaway}
An unreplicated, always-on shared expert creates a structural single-node
bottleneck. Replication trades additional resources for reduced
serialization; one replica per eight nodes removes this bottleneck in the
evaluated configuration.
\end{takeaway}

\begin{figure}[t]
  \centering
  \includegraphics[width=\columnwidth]{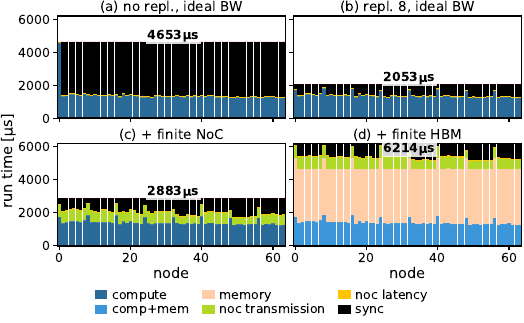}
  \caption{Ablation ladder for the serialization floor, per-node boundness:
    (a)~shared expert on one node; (b)~replicated; (c)~plus finite NoC
    bandwidth; (d)~plus finite HBM bandwidth. Top row: both bandwidths ideal.}

  \label{fig:boundness_ladder}
\end{figure}

Every DeepSeek-V3 token visits the shared expert in each MoE layer.
Without replication, one of 64 nodes serves the entire batch's shared-expert
load plus its routed share, regardless of routing skew.
Figure~\ref{fig:boundness_ladder} isolates this bottleneck. With ideal NoC
and HBM bandwidth (panels a,b), most nodes wait for the shared expert,
increasing $\bar t_{\text{sync}}$ in Equation~(\ref{eq:law}). Replication removes
this bottleneck and makes the schedule compute-bound. Restoring finite NoC bandwidth
introduces transmission time (c); restoring finite HBM bandwidth makes memory
dominant (d), while the shared-expert bottleneck remains absent. All headline performance
results use finite bandwidth.
MoEntwine's shadow-slot replication migrates \emph{hot routed experts} to
balance load; it neither models nor addresses the \emph{always-on shared
expert}, the source of this structural bottleneck~\cite{tang2026moentwine}.
The ablation identifies this source of synchronization and the cost of removing it:
replication distributes shared-expert computation across nodes and duplicates
weights (44\,MB of INT8 per layer per replica, against 64\,GB of per-node HBM).
Kimi K2 without replication shows the same shared-expert bottleneck
(Section~\ref{sec:results:generality}).

\begin{figure}[t]
  \centering
  \includegraphics[width=\columnwidth]{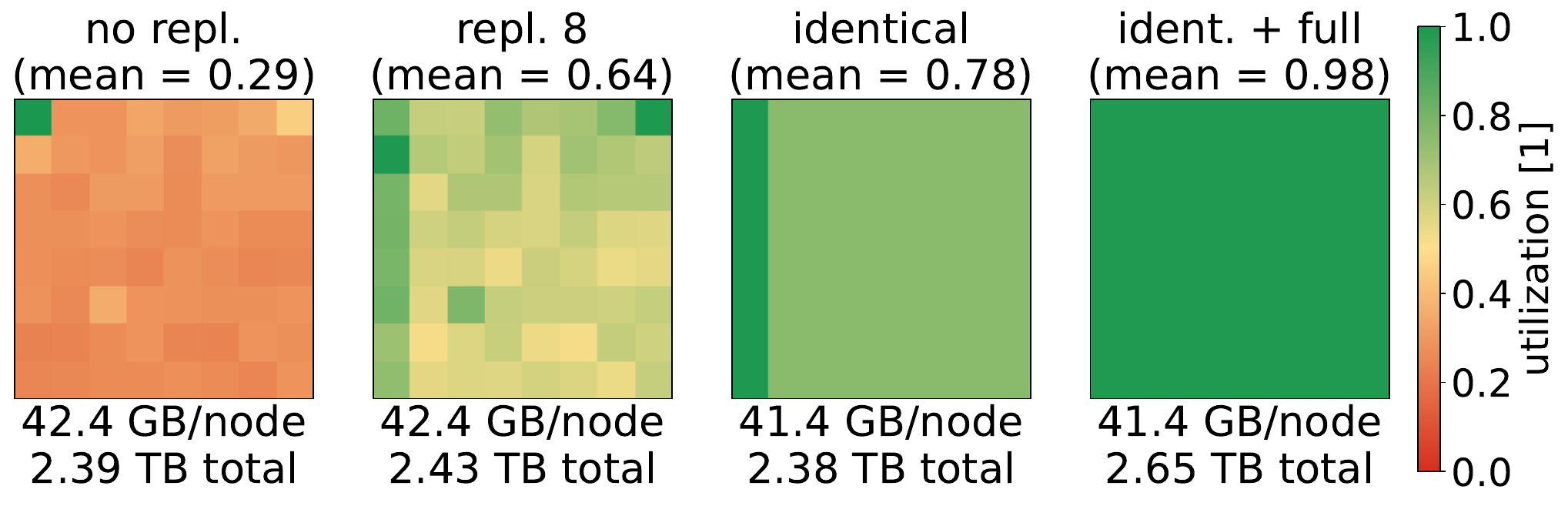}
  \caption{Per-node compute utilization at ideal NoC and HBM bandwidth for the
    four placements described in the text. Below each panel: maximum per-node and total
    HBM footprint (weights plus KV cache, batch 1024, prefill 2048).}
  \label{fig:utilization_repl}
\end{figure}

Residual imbalance after replication comes from the \emph{routed} experts:
their empirical selection frequencies are heavily skewed, with hot experts
attracting $3.2\times$ the balanced share in MoE layer~8 and $13.5\times$ in
layer~10. Idealized bandwidth isolates load balance
(Figure~\ref{fig:utilization_repl}). There, mean per-node
compute utilization rises from 29\% without replication to 64\% with
the shared expert on every eighth node, 78\% with load-aligned identical
distribution of hot experts, and 98\% with identical distribution plus full
replication. The last step only evens the shared load across replica nodes
in this idealized limit; one replica per eight nodes removes the shared-expert bottleneck
(Figure~\ref{fig:boundness_ladder}d).
Replication leaves the maximum per-node HBM footprint
unchanged; full replication raises the total from 2.38 to 2.65\,TB.

\subsection{Layer types: MoE dominates fabric sensitivity}
\label{sec:results:layertype}

\begin{takeaway}
MoE layers account for most fabric time; attention is
memory-bound on the SoW even at long context, and dense layers are
negligible. Fabric provisioning therefore primarily targets MoE communication.
\end{takeaway}

\begin{figure}[t]
  \centering
  \includegraphics[width=\columnwidth]{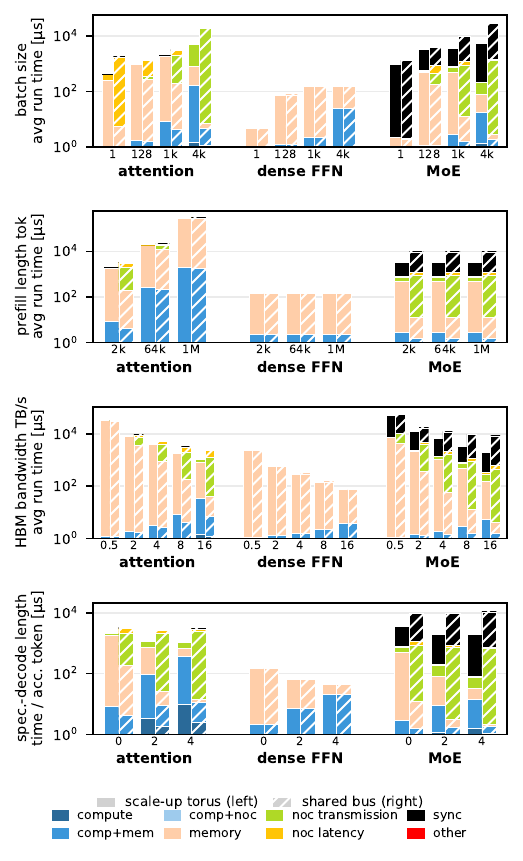}
  \caption{Per-node runtime by layer type and boundness component on the
    64-node torus and shared bus (hatched), varying one parameter per row.
    Bar heights show total runtime on a log axis; segments show proportional shares.}
  \label{fig:boundness_scaleupout}
\end{figure}

Figure~\ref{fig:boundness_scaleupout} decomposes per-node time by layer
category across two 64-node regimes, an on-wafer torus (2048\,GB/s,
15\,ns/hop) and a shared bus (300\,GB/s per bus, 1\,\textmu s/hop), varying
one parameter per row around a fixed baseline.
Except at batch one, MoE layers account for most NoC-transmission
and synchronization time. They dominate runtime until
long contexts make attention's KV reads dominant, yet attention's
fabric time stays flat from 2k to 1M-token prefill. Dense-layer times are identical
across fabrics, and torus attention is memory-bound, leaving MoE layers
to drive the fabric choice. On the shared bus, NoC
transmission and synchronization dominate MoE-layer time. This penalty grows with
batch, context, and speculation length but barely changes with HBM bandwidth.
The SoW mainly reduces dispatch and associated idle time.
The shared bus tracks an identically swept inter-node torus
(150\,GB/s, 280\,ns/hop; not shown) within 6\% on MoE-layer time wherever
memory binds, despite twice its nominal link bandwidth. Under heavier traffic it falls
behind (12\% at the baseline, 29\% under speculation), as more flows
contend for the shared buses.

\subsection{The bandwidth term is batch-dependent: a worked example}
\label{sec:results:batch}

\begin{takeaway}
The NoC bandwidth a decode instance needs depends on batch size.
A coarse compute-versus-communication split obscures whether latency or
transmission dominates communication.
\end{takeaway}

\begin{figure}[t]
  \centering
  \includegraphics[width=\columnwidth]{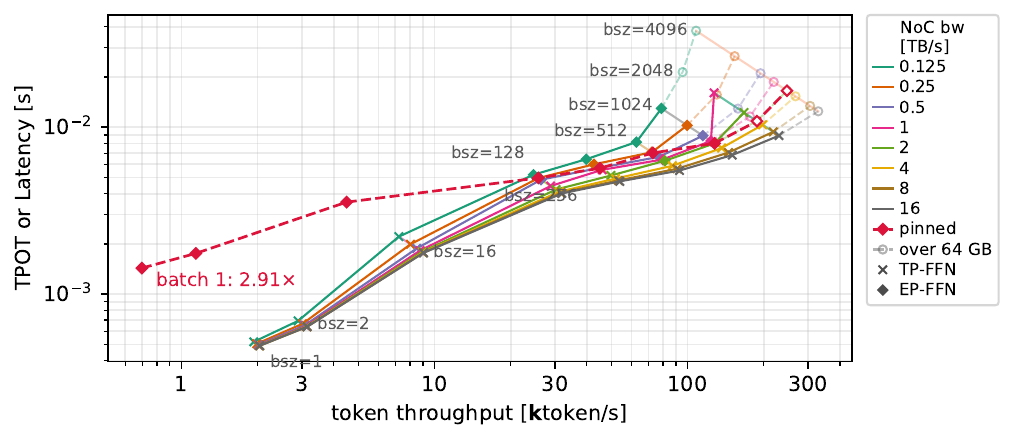}
  \caption{TPOT vs.\ throughput on the 64-node folded torus, one front per NoC
    link bandwidth (0.125--16\,TB/s); \protect~hollow markers exceed the 64\,GB
    per-node HBM. Red dashed: 2\,TB/s at one fixed mapping (expert-parallel FFN).}
  \label{fig:nocbw_vs_bsz}
\end{figure}

Figure~\ref{fig:nocbw_vs_bsz} sweeps the SoW NoC link bandwidth across
0.125--16\,TB/s at each batch size, searching over
the attention split, FFN mapping, and shared-expert replication.
Each point uses the fastest mapping at its batch and link bandwidth. At 2\,TB/s, a tensor-parallel
FFN wins through batch 256, with each node reading $1/64$ of the active expert weights;
expert parallelism (diamonds) wins from about batch 512. At 0.5\,TB/s and below,
expert parallelism wins from batch 128; at 4\,TB/s and above, the tensor-parallel
FFN wins at every batch. Compared with a fixed mapping (red dashed),
the search gains $2.9\times$ at batch 1, where attention is also fully tensor-parallel. Small batches are
insensitive to link bandwidth across two orders of magnitude: latency dominates
their communication cost, while memory dominates total runtime at 15\,ns.
At batch 1, memory-only work accounts for 93.8\% of runtime and NoC latency for 5.2\%;
at 300\,ns, latency accounts for 52.3\%.
Large batches gain throughput from additional
bandwidth until the memory component of $\bar t_{\text{local}}$ binds. On the 2\,TB/s folded-torus link of Table~\ref{tab:fabricparams}, throughput
spans $2.0$\,ktoken/s at batch 1 to $167$\,ktoken/s at batch 2048, the largest
batch that fits the 64\,GB per-node HBM capacity at prefill 8k. Only a
tensor-parallel FFN fits at that batch, in $62.6$\,GB; an expert-parallel FFN
needs $67.6$\,GB and stops one batch earlier at $128$\,ktoken/s, so the capacity
limit moves with the mapping. Halving the links to 1\,TB/s leaves
batch 1 at $2.0$\,ktoken/s but lowers batch 2048 to $127$;
doubling them to 4\,TB/s raises it to $198$\,ktoken/s.

A single communication category obscures the bandwidth response:
at batch 1, NoC latency dominates communication
(Figure~\ref{fig:nocbw_vs_bsz}: widening links 128$\times$ gains only $1.06\times$).
Hop count and per-hop latency affect this communication cost;
speculation also amortizes node-local work (Section~\ref{sec:results:spec}).
At batch 4096 (beyond modeled HBM capacity), NoC transmission dominates:
wider links improve throughput nearly linearly until memory binds,
while speculation helps little.

The same mechanism applies at longer contexts: larger KV caches raise the memory term,
so the frontiers saturate earlier.

\subsection{Dispatch scheme: multicast vs.\ point-to-point all-to-all}
\label{sec:results:dispatch}

\begin{takeaway}
On a bandwidth-rich fabric, router-level multicast and deployed
point-to-point all-to-all differ by only $0.5\%$, while all-gather trails by
21\%. Under the per-node memory limit, the first two remain close and
all-gather's deficit narrows to $11\%$. Despite $1.7\times$ lower
trace-injected MoE traffic, multicast offers little gain here. Its benefit
depends on relieving transmission or network waits on the critical path.
\end{takeaway}

We compare point-to-point all-to-all~\cite{deepseek2025deepep},
optimized all-gather, and unchained and chained multicast
(Section~\ref{sec:method:sim}) on the same fabric and workload.

\begin{figure}[t]
  \centering
  \includegraphics[width=\columnwidth]{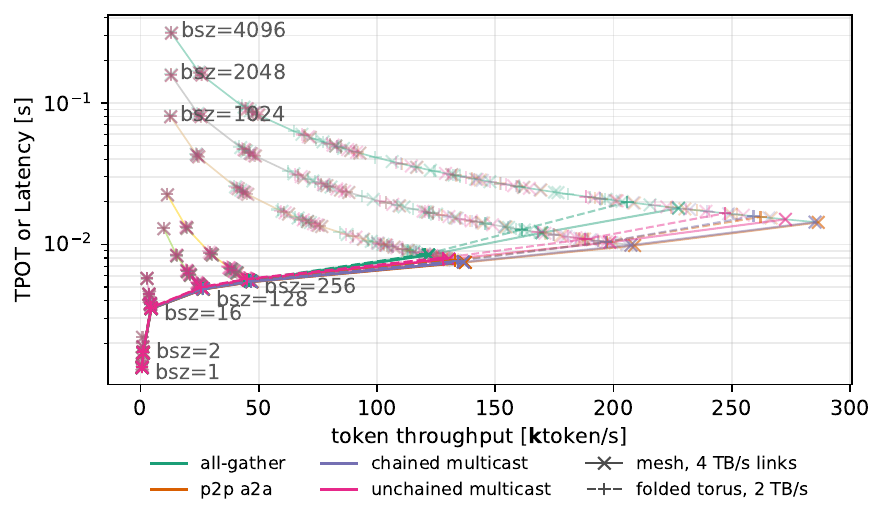}
  \caption{TPOT vs.\ throughput for the four dispatch carriers: mesh solid
    (4\,TB/s per link), folded torus dashed (2\,TB/s),
    prefill 8k, HBM 8\,TB/s.}
  \label{fig:dispatch_frontier}
\end{figure}

Figure~\ref{fig:dispatch_frontier} compares the four frontiers on the 64-node
mesh (4\,TB/s links) with 64\,GB of HBM per node; faint extensions exceed this capacity.
All four expert-parallel schemes fit batches of at most 1024 at
the figure's 8k-token prefill. In this range, decode is memory-bound and the frontiers converge: through batch 256,
all four differ by at most $3.5\%$. At the capacity limit, chained multicast
stays within $0.6\%$ of deployed all-to-all and unchained multicast within $5\%$,
while all-gather's deficit is $11\%$.
The schemes diverge most
on the capacity-unconstrained extensions at large batch, where all-gather is
slowest because it delivers each node's entire local activation batch to
every expert-hosting node. Its
throughput falls $21\%$ below the deployed baseline at batch 4096 ($227$
against $287$\,ktoken/s). The deployed
point-to-point all-to-all unicasts only the routed tokens, and at batch 4096
it nearly matches chained multicast, $286.5$ against $285.2$\,ktoken/s, while leading
unchained multicast by $5\%$. Multicast still saves bytes: a tree carries each activation over
each shared link once, whereas all-to-all sends a copy per destination.
Summed over all 64 nodes, trace-injected MoE bytes per layer are
$1.7\times$ lower with multicast. NoC transmission accounts for
$6\%$ of the attributed time at batch 4096 and $2.7\%$ at the capacity limit.
These node-mean shares do not bound dispatch speedups: extra routed traffic
can extend network waits recorded as synchronization. The
all-gather deficit is a bandwidth cost that appears as synchronization: each
broadcast crosses every link of its spanning tree, so the fabric moves
$4.6\times$ the deployed baseline's routed link bytes over the full run,
and every MoE layer stalls until
its 64 broadcasts drain. Synchronization holds $32\%$ of attributed time on
the all-gather frontier at batch 4096 against $14\%$ on the deployed baseline.
Quadrupling link bandwidth removes $97\%$ of the TPOT gap, supporting a bandwidth cause.
Comparing multicast only with all-gather would therefore overstate its benefit.
On the lower-bandwidth TPU-v4 pod, multicast
raises throughput by $1.14$--$1.18\times$ (Figure~\ref{fig:law}(b)).

\begin{figure*}[t]
  \centering
  \includegraphics[width=0.98\textwidth]{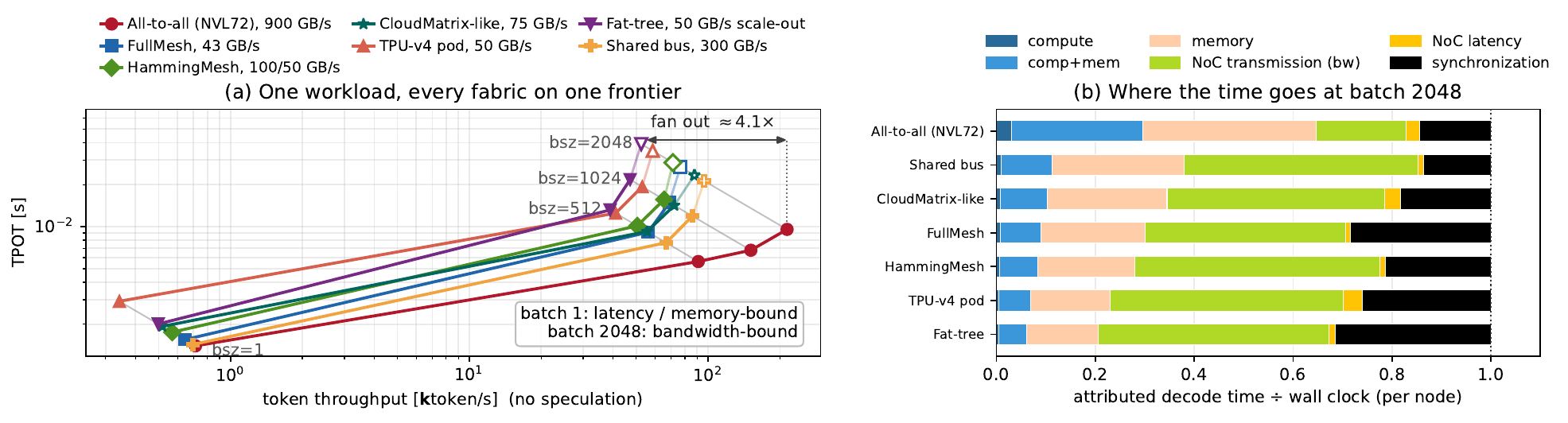}
  \caption{One DeepSeek-V3 workload on every fabric (64 nodes, prefill 2048,
    HBM 8\,TB/s, best attention split). \textbf{(a)}~Throughput vs.\ TPOT,
    nominal link bandwidth in the legend; \protect~hollow: over 64\,GB per-node
    HBM. \textbf{(b)}~Attribution at batch 2048.}
  \label{fig:crossfabric}
\end{figure*}

\subsection{Topology matters less than dispatch and placement}
\label{sec:results:topo}

\begin{takeaway}
At equal bisection cost, the choice between an SoW mesh and
a folded torus moves the decode frontier far less than the dispatch scheme
and expert placement do.
\end{takeaway}

The dashed frontiers in Figure~\ref{fig:dispatch_frontier} show a folded torus at the
mesh's bisection cost. They track the mesh for every dispatch scheme, suggesting
that the fixed mesh studied by MoEntwine~\cite{tang2026moentwine} is one of several
competitive SoW topologies for this workload.

\subsection{The cross-fabric frontier}
\label{sec:results:crossfabric}

\begin{takeaway}
For the same DeepSeek-V3 workload across deployed fabric classes,
routing and link contention shape the performance ordering alongside nominal
bandwidth. Throughput spans a factor of
$4.1\times$ at batch 2048; batch-one performance varies less
because decode is latency- and memory-bound.
\end{takeaway}

The fabrics of Table~\ref{tab:fabricparams} span $18\times$ in
per-node bandwidth (50\,GB/s fat-tree to the 900\,GB/s NVL72
aggregate) and a comparable range in per-hop latency.
Every fabric connects the same 64 nodes; cost, area, and power are not normalized.
This comparison explains runtime, not hardware efficiency.

Figure~\ref{fig:crossfabric}(a) replays that workload on each fabric with the
dispatch scheme fixed at router-level multicast (dispatch schemes are compared in
Section~\ref{sec:results:dispatch}) and shared-expert replication fixed at
$\times 8$. At batch one, throughput falls in a narrower
$0.34$--$0.71$\,ktoken/s band: one token per step routes to few experts, so
decode is latency- and memory-bound and the fabric is nearly idle. As the batch
grows, throughput diverges to a $4.1\times$ spread at batch 2048, from
$214$\,ktoken/s on the switched all-to-all to $52.5$\,ktoken/s on the fat-tree.
Accounting for EP-kernel issue limits as compute time
(Section~\ref{sec:validation:nvl72}) narrows the switched-all-to-all versus fat-tree gap to
$3.2\times$ under point-to-point dispatch and puts the CloudMatrix-like fabric below the fat-tree.
The issue rates are one-sixth of NVLink bandwidth, one-quarter of Unified Bus bandwidth,
and 90\% of InfiniBand port bandwidth. With multicast, each token is issued once;
the gap remains $3.8\times$, and the CloudMatrix-like fabric and fat-tree tie.
Nominal link bandwidth alone does not rank them. The
three fabrics built from 50\,GB/s links spread from $52.5$ (fat-tree)
to $71$\,ktoken/s (HammingMesh). The full mesh, whose fourteen direct 43\,GB/s
links per node carry each flow without switch contention, beats all three at
$77$\,ktoken/s, and the shared bus, whose two 300\,GB/s buses match the
full mesh's $\approx\!600$\,GB/s per-node aggregate, beats even the full
mesh at $96$\,ktoken/s.
Panel~(b) attributes the gap using Equation~(\ref{eq:law}). On every
scale-out fabric except the rack-scale switched all-to-all, NoC transmission
is the largest component of attributed decode time, at $40$--$50\%$ of wall
clock. On the 900\,GB/s rack domain, node work exceeds transmission ($65\%$
vs.\ $18\%$), and the memory roofline
binds,
while the slowest fabric, the fat-tree, also carries the most synchronization
($31\%$). The latency term is negligible
at this batch. At batch one, latency separates the fabrics while
transmission accounts for at most $5\%$ of wall clock on each. The frontiers
therefore converge, and speculation (Section~\ref{sec:results:spec}) can amortize latency.

\begin{figure*}[t]
  \centering
  \includegraphics[width=\textwidth]{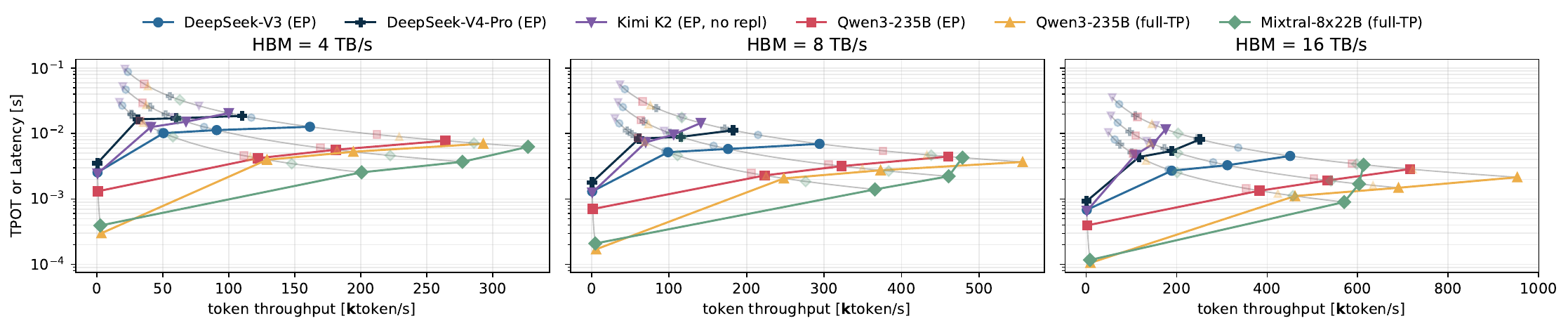}
  \caption{TPOT vs.\ token throughput on the 64-node folded torus for the
    five models of Section~\ref{sec:method:traces}, one panel per HBM bandwidth;
    gray curves join equal batches. NoC 2\,TB/s per link, 15\,ns/hop, prefill 2048.}
  \label{fig:newmodels}
\end{figure*}
\subsection{Speculation divides the latency term}
\label{sec:results:spec}

\begin{takeaway}
Speculation amortizes latency and weight reads at small to moderate batch.
Its benefit diminishes at large batch, where every verified draft adds work.
\end{takeaway}

On the SoW mesh of Figure~\ref{fig:law}(c), batch-1 one-token speculation
gains $1.49\times$, $1.53\times$, and $1.60\times$ at 15, 100, and 300\,ns/hop,
using $\tau_1=1.8$ and excluding draft execution. The same attention split
wins among the two tested at every latency. The benefit persists, but
absolute TPOT increases from 0.950 to 1.125 and 1.537\,ms.
Longer drafts can reduce performance at large batch. On scale-out fabrics, the same
$1/\tau$ mechanism can yield larger gains because it amortizes a larger
latency term. The one-step $\tau$ value agrees with DeepSeek's production MTP datapoint;
longer drafts use the acceptance model in Section~\ref{sec:method:spec}.

\subsection{Generality beyond DeepSeek-V3}
\label{sec:results:generality}

Four additional models probe the law (Section~\ref{sec:method:traces}). DeepSeek-V4-Pro and
Kimi K2 ($E/D=6$ at 64 nodes) share DeepSeek-V3's architecture, in which
an unreplicated shared expert on one node imposes a serialization floor.
Qwen3-235B and Mixtral-8$\times$22B lack shared experts;
their synchronization reflects routed-expert imbalance and communication. All five
show a memory-bound small-batch region followed by throughput saturation
(Figure~\ref{fig:newmodels}).

Qwen3-235B is evaluated with both expert mappings, isolating the placement
trade-off. Full tensor parallelism shards every expert across all 64 nodes, so
each node reads only $1/64$ of the activated expert weights per token. At
batch~1, its TPOT is $3.7$--$4.4\times$ lower than with expert parallelism and
reaches a TPOT of 0.106\,ms at 16\,TB/s, the lowest we simulate. It also
achieves higher peak throughput (953 versus 716\,ktoken/s at 16\,TB/s), because
without a shared expert or routing skew the dispatch and synchronization of
expert parallelism outweigh the all-reduces that sharding adds. Quadrupling HBM bandwidth lifts
Qwen3's expert-parallel peak throughput by $2.7\times$, Mixtral's tensor-parallel
peak by $1.9\times$, and Qwen3's by $3.3\times$. Qwen3's 716\,ktoken/s
expert-parallel peak exceeds DeepSeek-V3's 451, reflecting its smaller active parameter count (22\,B
versus 37\,B), no shared expert, and uniform routing; tensor-parallel Mixtral-8$\times$22B reaches
613\,ktoken/s. DeepSeek-V3's memory-bound small-batch regime and batching gain
carry over, but the placement crossover does not: in these sweeps, Qwen3
favors tensor parallelism at every batch, whereas DeepSeek-V3 can favor EP.

DeepSeek-V4-Pro changes attention while retaining DeepSeek-V3's mapping
and replication choices. Expert count, active parameters,
and routing also differ, precluding an isolated attention ablation.
Its frontier reaches $0.56$--$0.68$ of DeepSeek-V3's peak throughput.
At batch~1, weight reads dominate: V4-Pro is $1.36$--$1.38\times$ slower,
close to its $1.32\times$ larger active parameter count. At larger batches,
V4-Pro is $1.2$--$2.4\times$ faster with attention tensor-parallel across
all 64 nodes and $1.06$--$1.84\times$ slower with data-parallel attention.
Thus V4-Pro benefits when attention spans every node and context dominates,
but loses when each batch group performs full attention; peak throughput favors DeepSeek-V3.
We simulate V4-Pro at FP16
while its checkpoint stores routed experts in FP4. This quadruples the modeled bytes
read for those weights and can affect both the performance gap and frontier shape.

Kimi K2 provides a second shared-expert comparison. Its restricted sweep
routes uniformly without shared-expert replication, exposing the
shared-expert bottleneck. Its synchronization share grows
from $36\%$ to $65\%$ of attributed decode time as HBM bandwidth quadruples
(Section~\ref{sec:results:repl}) against replicated DeepSeek-V3's
$9$--$24\%$, and K2's unreplicated peak stays at
$176$\,ktoken/s while DeepSeek-V3 reaches $451$. This sweep does not evaluate K2 replication.

\vspace{2pt}\noindent\textbf{Limitations.} SoW results are simulated
by a model checked on three deployed fabric classes (Section~\ref{sec:validation}). The 64-node study replays measured routing without expert load
balancing; balanced routing raises batch-2048 throughput by 0.5\% on the SoW
to 12\% on the fat-tree and reorders no fabric of
Figure~\ref{fig:crossfabric}. Between balanced routing and squared measured
expert loads the batch-2048 spread ranges from $3.7$ to $5.0\times$, and only
the CloudMatrix-like fabric and the full mesh, $1.15\times$ apart, swap.
The main sweeps charge links at line rate without EP-kernel issue overhead
(Section~\ref{sec:validation:nvl72}). Three alternative link-sharing rules
change 64-node TPOT by at most 6.2\%, and removing
all synchronization preserves the fabric order. These sensitivities and the issue-rate
results above qualify the roughly $4\times$ spread in Figure~\ref{fig:law}(a);
they do not establish a universal upper bound. Large
all-reduce groups fall back to a ring, V4-Pro and Qwen3
retain the modeled fabric tiers, three additional models route uniformly, multicast
rates are unanchored (measured switch multicast~\cite{khalilov2024mcast} is
CPU-bound), and request-arrival traces are not modeled.

\section{Conclusion}
\label{sec:conclusion}

Boundness links per-node time attribution to fabric sizing through three levers. In Kimi K2, an unreplicated shared expert leaves $36$--$65\%$ of decode time in synchronization. For DeepSeek-V3, one replica per eight nodes removes the shared-expert bottleneck, improving throughput by $1.7\times$ on the TPU-v4 pod's 50\,GB/s links. Multicast adds $1.14\times$ there ($2.0\times$ together), with little gain on the bandwidth-rich SoW. At batch~1, speculation gains $1.5\times$ with the production-measured $\tau=1.8$. Batch size sets the dominant term: one 2\,TB/s SoW fabric spans 2.0--167\,ktoken/s across batches 1--2048, and the modeled deployed fabric classes differ by $4.1\times$ at batch 2048. MoE layers dominate fabric time, so the attribution identifies which communication term to improve at each operating point.

\begin{acks}
A general-purpose large language model, used through an agentic coding
assistant, contributed under the authors' direction. It helped improve the writing
and write LaTeX from author-supplied drafts and results, implemented and debugged
parts of the simulator, helped organize and monitor simulation sweeps on the
cluster, and wrote analysis and plotting scripts. The authors designed the
simulator, the attribution method and every experiment, reviewed all code changes,
and checked every reported number and reference against the data and the cited
sources.
\end{acks}

\bibliographystyle{ACM-Reference-Format}
\bibliography{refs}

\end{document}